\documentclass[letterpaper,11pt]{article}
\usepackage[T1]{fontenc}
\usepackage[utf8]{inputenc}
\usepackage[margin=1in]{geometry}
\usepackage{amssymb}
\usepackage{amsmath}
\usepackage[utf8]{inputenc}
\usepackage{algorithm}
\usepackage[noend]{algpseudocode}
\usepackage{todonotes}
\usepackage[utf8]{inputenc}
\usepackage[OT4]{fontenc}
\usepackage[noadjust]{cite}
\usepackage[hypertexnames=false]{hyperref}
\hypersetup{
    colorlinks=true,
    linkcolor=blue,
    citecolor=blue,
    urlcolor=cyan,
}
\usepackage{authblk}

\usepackage{amsfonts}
\usepackage{graphicx}
\usepackage{hyperref}
\usepackage{cleveref}
\usepackage{bbm}
\usepackage{comment}
\usepackage{color}
\usepackage{framed}
\definecolor{shadecolor}{gray}{0.955}

\usepackage{pgf}
\usepackage{tikz}
\usepackage{wrapfig}
\usetikzlibrary{arrows,automata}

\newcommand{\Oh}{\mathcal{O}}
\newcommand{\cupdot}{\mathbin{\mathaccent\cdot\cup}}
\newcommand{\abs}[1]{\left| #1 \right|} 
\newcommand{\pa}[1]{\left( #1 \right)}

\usepackage{amsthm}
\usepackage{thmtools}

\crefname{problem}{problem}{problems}

\declaretheorem[numberwithin=section]{lemma}

\title{Lower Bounds for the Majority Problem}

\title{Tight Lower Bound for the Ordered Majority Problem\footnote{Partially supported by the Polish National Science Centre grant number 2023/51/B/ST6/01505.}}
\author[1]{Antoni Buraczewski}
\author[1]{Pawe\l{} Gawrychowski}
\affil[1]{Institute of Computer Science, University of Wrocław, Poland}
\date{}
\begin{document}
\maketitle
\thispagestyle{empty}

\begin{abstract}
A well-known exercise asks for finding, among $n$ coloured balls, a ball of colour that appears more than $\lfloor n/2\rfloor$ times,
by repeatedly checking if the colours of two balls are equal.
For deterministic algorithms, $\lfloor 3n/2\rfloor-2$ such comparisons
are known to be sufficient and necessary in the worst case since the early 90s,
and Gawrychowski, Suomela, and Uznański [SWAT 2016] designed a Las Vegas approach
that uses $1.17n$ comparisons with high probability.
Baral introduced in his Master's thesis the more powerful (but natural) model of ordered comparisons,
which assume a total order on the colours. Each comparison either
concludes that the colours are equal or returns the ball of smaller (in the total order) colour.
He designed a Las Vegas algorithm
using $n+o(n)$ ordered comparisons with high probability, and asked for a lower bound.
We show that $n-o(n)$ ordered comparisons are necessary in expectation.
\end{abstract}

\section{Introduction}

Consider a stream of $n$ items in which we want to find a majority item: an item that occurs more than
$\lfloor n/2\rfloor$ times. Such an item, if it exists, is of course unique. A classical solution is the MJRT algorithm designed
by Boyer and Moore in 1980 (but published in 1991~\cite{MJRTY}) which finds a majority item in two passes over the stream.
More precisely, the first pass identifies a single candidate, and the second pass
verifies if it really is a majority item. The only operation performed on the items is comparing if
two items are equal, and at most $2n-2$ such operations are performed. This
is a special case of detecting frequent items, or \emph{heavy hitters}, which is perhaps the most studied problem in
the area of streaming algorithms due to its relevance to large-scale real-time systems. In a more general version, this
becomes finding, for a parameter $k$, all items that occur at least $\lfloor n/k\rfloor$ times~\cite{DBLP:journals/scp/MisraG82}.

The natural question is whether $2n-2$ comparisons are necessary to find a majority item. To formalise this, let us
rephrase the problem as follows. We are given $n$ coloured balls, and in a single step we can check if the
colours of two balls are equal. We aim to find a ball of colour that appears more than $\lfloor n/2\rfloor$ times (or determine
that there is none) using as few such comparisons as possible. Fischer and Salzberg~\cite{FischerSalzberg} showed
that $\lfloor 3n/2\rfloor-2$ comparisons are always sufficient and necessary in the worst case. Their algorithm also
proceeds in two passes, but attempts to carefully reuse the information between the passes. To establish a lower bound,
they design an adversary that ``fools'' any algorithm using less comparisons. However, such an approach
works only for showing a lower bound for deterministic algorithms. The question whether fewer
comparisons suffice in expectation has been overlooked in the literature until the work of
Gawrychowski, Suomela, and Uznański~\cite{DBLP:conf/swat/GawrychowskiSU16}. Their first contribution was a Las Vegas
algorithm for this problem that uses only $7/6n+o(n) < 1.17n+o(n)$ comparisons with high probability. That is, if a majority item
exists then their algorithm identifies one, and otherwise it reports that there is none, and the expected number of comparison
is calculated with respect to the randomness internally used by the algorithm (but there is no assumption
that the input itself is chosen randomly). On the lower bound side, they showed that the expected number of comparisons
used by any such algorithm is at least $1.019n-o(n)$. To establish this, they use the Yao's principle that allows them to
design a distribution on the inputs, and argue that any \emph{deterministic} algorithm needs to use that many comparisons
in expectation if we choose an input from this distribution. To analyse the behaviour of a deterministic algorithm on such a distribution
of inputs, they use a (somewhat implicit) potential-based argument.
Very recently, a matching (up to lower-order terms) lower bound of $7/6n-\Oh(n^{99/100})$ comparisons in expectation has been claimed~\cite{qin2026tightlowerboundrandomized}.

Arguably, requiring that the majority is determined solely by checking if the colours of two balls are identical
is somewhat restrictive. Going back to the original motivation, it is plausible that the stream items are some basic
types such as integers or strings, and a comparison
between items $x$ and $y$ returns that $x<y$, $x=y$, or $x>y$. Even if the items are more complex objects, we
can compare the internal binary representations. Thus, in the ordered majority
problem we have a total order on the colours and in a single step we can compare (in this total order) the colours of two balls.
As observed by Baral~\cite{Bar22},
the lower bound of Gawrychowski, Suomela, and Uznański~\cite{DBLP:conf/swat/GawrychowskiSU16} crucially uses
the fact that the algorithm can only check equality of two balls (even in the warm-up variant showing that $n-o(n)$
comparisons are necessary) and does not imply any statement about the number of comparisons necessary for the ordered
majority problem. In fact, Baral~\cite{Bar22} was able to design a better algorithm for this problem that uses only $n+o(n)$ comparisons
with high probability. With no lower bound in hand it was not clear if this is the best possible.

\paragraph{Our contribution. } We prove that any Las Vegas algorithm for the ordered majority problem needs to use $n-o(n)$
comparisons in expectation, proving optimality of Baral's approach.
We use the same distribution
on inputs as in~\cite{DBLP:conf/swat/GawrychowskiSU16}: with probability $1/n$ the colour of each ball is chosen
independently and uniformly from $[n]$, and with probability $1-1/n$ the colour of each ball is chosen
independently and uniformly from two colours. Our main conceptual contribution is ``guessing'' an appropriate potential
function that allows us to lower bound the number of comparisons performed in expectation on an input chosen from such a distribution.

\section{Preliminaries \label{sec:prelim}}

\paragraph{Model. } In the ordered majority problem we are given $n$ coloured balls, numbered from 1 to $n$, and denote the colour of the $i$-th ball by $c_{i}\in \{1,2,\ldots,n\}$.
We assume that there is a total order on the colours and a single step consists in
determining, for any $i$ and $j$, whether $c_{i} < c_{j}$, $c_{i} = c_{j}$, or $c_{i} > c_{j}$ (ordered comparison).
The goal
is to determine if there exists a ball of majority colour, that is, an $i$ such that there are more than $\lfloor n/2\rfloor$
balls with colour $c_{i}$.

\paragraph{Las Vegas randomisation. } We consider Las Vegas algorithms.
The input is fixed before starting the algorithm. Then, the algorithm proceeds in steps as defined
above. The decision which query to issue next depends on the results of the queries issued so far and the random choices of
the algorithm. The answer reported by the algorithm needs to always be correct. That is, if the algorithm reports ball
$i$ as a majority then, for any input consistent with the comparisons performed so far, $c_{i}$ is the majority colour.
Similarly, if the algorithm reports that there is no majority colour, this needs to be the case for any input consistent with the 
performed comparisons. The number of steps is a random variable and we are interested in its expected value.

\paragraph{Yao's principle. } To lower bound the number of steps in any Las Vegas algorithm for the ordered majority problem, we apply the Yao's principle~\cite{DBLP:conf/focs/Yao77}. This reduces our task to the following.
First, we need to fix a distribution on the inputs.
Second, we need to argue that, for any deterministic algorithm, the expected number of steps on an input chosen from the
fixed distribution is at least as large as the lower bound. We will use the same distribution
as in~\cite{DBLP:conf/swat/GawrychowskiSU16}: with probability $1/n$ we choose
every $c_{i}\in \{1,2,\ldots,n\}$ independently and uniformly at random, and with the remaining probability $1-1/n$ we choose
every $c_{i}\in \{1,2\}$ independently and uniformly at random. This reduces showing
a lower bound for any Las Vegas algorithm to showing a lower bound
for any deterministic algorithm solving the following problem.

\begin{restatable}{problem}{binintermediate}
We are given $n$ balls, each having one of two colours chosen independently and uniformly at random.
In a single step, we can compare the colours of any two balls, and need to correctly report which colour is the majority
(or declare that neither of them is). Further, for any colouring (not necessarily using only two colours) consistent
with the comparisons performed by the algorithm, the reported answer needs to still be the same.
\label{prob:bin_intermediate}
\end{restatable}

\section{Binary Majority Problem}

Consider an algorithm that solves \Cref{prob:bin_intermediate}. To lower bound its expected number of comparisons,
we need to analyse its knowledge about the input. It is convenient to define a comparison graph in which each node corresponds
to a ball and there is an edge between any two balls that have been already compared (irrespectively of the result of this comparison).
A \emph{component} is a subset of balls corresponding to a connected component in this graph.
We can similarly define an equality graph in which each node still corresponds to a ball but now we only have edges between
any two balls that have been compared with the result being equality. An \emph{equality class} is a subset of balls corresponding to
a connected component in this graph.

We will refer to the two colours as the greater and the smaller.
For each component, we have two cases. In a monochromatic component, all balls
are of the same colour, and we don't yet know if it is greater or smaller.
In a dichromatic component, for each ball we already know its colour (and there is at least
one ball of each of the two colours).
We will denote by $A$ and $B$
the sets of balls which are known to be of greater or smaller colour, respectively.
$A \cupdot B$ will then be the union of all dichromatic
components. The rest of the balls forms a family of monochromatic components $\chi = \{X_1, \ldots, X_k\}$, for some $k$.

Let us now analyse how a comparison affects the components. We think that, instead of choosing the whole
input at random in the very beginning, we defer choosing the colour of each ball as long as possible.
\begin{itemize}
	\item If we compare two balls which are from the same component, nothing changes.
	\item If we merge two components $C_1, C_2 \subset A \cupdot B$ then we have already known the result of comparisons between any two balls from $C_1$ and $C_2$. Although this does not give us any additional information, it can be done for verification purposes.
	\item If we merge $X \in \chi$ with a component $C \subset A \cupdot B$, then with probability $\frac 12$ all balls of $X$ have the greater colour and are inserted into $A$. Otherwise, they are added to $B$.
	\item If we merge $X, Y \in \chi$ and they are of the same colour (which occurs with probability $\frac 12$), then we just delete $X, Y$ from $\chi$ and insert $X \cup Y$ into $\chi$.
	\item If we merge $X, Y \in \chi$ and they are of different colours (which happens with probability $\frac 12$), then we remove $X, Y$ from $\chi$. Next, depending on whether the colour of $X$ or $Y$ is bigger (both events are equiprobable), we insert $X$ and $Y$ into $A$ and $B$ or vice versa.
\end{itemize}

 We will introduce a stochastic process similar to total balance used in prior work:
\[T = \pa{\abs{A} - \abs{B}}^2 + \sum_{X \in \chi}\abs{X}^2.\]
To prove that it is a martingale, consider the expected change of $T$ after merging two components.
We analyse the possible cases using the formula $x^{2}+y^{2} = \frac 12 \pa{x + y}^2 + \frac12\pa{x - y}^2$:
\begin{itemize}
	\item If we compare balls from the same component or merge two components $C_1, C_2 \subset A \cupdot B$ the value of $T$ stays the same because $A, B, \chi$ remain the same.
	\item If we merge $X \in \chi$ with a component $C \subset A \cupdot B$ then $\abs{A} - \abs{B}$ will change by $\pm\abs{X}$ so by the formula applied to $x = \abs{A} - \abs{B}$ and $y = \abs{X}$ the expected change of $T$ is $0$.
	\item If we merge $X, Y \in \chi$ then with probability $\frac 12$:
		\begin{itemize}
			\item if they are of the same colour then the change of $T$ is $\pa{\abs{X}+\abs{Y}}^2 - \abs{X}^2 - \abs{Y}^2$,
			\item if they are of different colours, the value of $\abs{A} - \abs{B}$ changes by $\pm\pa{\abs{X}-\abs{Y}}$. Therefore, by applying the formula to $x = \abs{A} - \abs{B}$ and $y = \abs{X} - \abs{Y}$ we can see that the expected increase of $\pa{\abs{A} - \abs{B}}^2$ is $\pa{\abs{X} - \abs{Y}}^2$. Moreover, the sum of the squares of the sizes of the components in $\chi$ decreases by $\abs{X}^2 + \abs{Y}^2$.
		\end{itemize}
	   Using the formula for $x = \abs{X}$ and $y = \abs{Y}$ we obtain that the expected change of $T$ is 0.
\end{itemize}

Initially, $T=n$ because all components are singletons. As $T$ is a martingale, we have proven the following:
\begin{lemma}
	The expected value of $\pa{\abs{A} - \abs{B}}^2 + \sum_{X \in \chi}\abs{X}^2$ at termination of the algorithm for the ordered binary problem is $n$.
\end{lemma}

We assume that (i) the number of balls of each colour is at most $\frac n2 + \Oh(\sqrt{n})$ and the majority exists,
and (ii) the value of $T$ at termination of algorithm is at most $n^{\frac32}$.
Both events occur with probability at least $1-\Oh(n^{-\frac12})$, the first by Chernoff's bound and the second by Markov's inequality.

Let us focus on the number of components at the termination of the algorithm. For the verification purposes, the algorithm cannot
return that a colour is the majority unless at least $\frac n2$ balls of that colour belong to the same main component.
Hence, since there are at most $\frac n2 + \Oh(\sqrt{n})$ balls of the majority colour, they belong to at most $\Oh(\sqrt{n})$ different
components and $A\cupdot B$ is partitioned into at most $\Oh(\sqrt{n})$ different components. Moreover, the main component cannot
be in $\chi$ due to the upper bound on $T$, so it is a subset of $A\cupdot B$ and $\max\pa{\abs{A}, \abs{B}} \geq \frac n2$.
By $\pa{\abs{A}-\abs{B}}^2 \leq T\leq n^{\frac32}$ we get $\abs{\abs{A}-\abs{B}} \leq n^{\frac 34}$. Combining these two facts,
we get $\abs{A}+\abs{B} \geq n - n^{\frac 34}$. As the number of comparisons between balls of one particular component is at
least its size minus one (because it is connected), the number of all comparisons is at least
\[\abs{A\cupdot B} - \text{number of components in}\ A\cupdot B\ \geq n - n^{\frac 34} - \Oh(n^{\frac12}).\]
For an input chosen from our distribution, the expected number of comparisons is thus at least
\[\pa{1 - \Oh(n^{-\frac12})}\cdot \pa{n - n^{\frac 34} - \Oh(n^{\frac12})} \geq n - 2n^{\frac 34} = n-o(n).\]

\bibliographystyle{alpha}
\bibliography{majbiblio}

\end{document}